\documentclass[12pt]{article}

\usepackage{newtxtext,newtxmath}
\usepackage{mathcomp}

\usepackage{graphicx}

\usepackage[letterpaper,margin=1in]{geometry}

\renewenvironment{abstract}
	{\quotation}
	{\endquotation}

\date{}

\makeatletter
\renewcommand{\fnum@figure}{\textbf{Figure \thefigure}}
\renewcommand{\fnum@table}{\textbf{Table \thetable}}
\makeatother

\usepackage{scicite}

\usepackage{url}

\newcommand{\subm}[1]{_{\mathrm{#1}}}  
\newcommand{\spsm}[1]{^{\mathrm{#1}}}  
\newcommand{\CRA}{CeRh$_2$As$_2$~}

\def\scititle{
	High-Field Odd-Parity Superconductivity in the Locally Noncentrosymmetric Superconductor CeRh$_2$As$_2$
}
\title{\bfseries \boldmath \scititle}

\author{
	Shiki~Ogata$^{1\ast}$,
    Takuto~Yamada$^{1}$,
    Shunsaku~Kitagawa$^{1}$,
    Kenji~Ishida$^{1}$,\and
	Manuel~Brando$^{2}$,
    Elena~Hassinger$^{3,2}$,
    Christoph~Geibel$^{2}$,
    Seunghyun~Khim$^{2}$\and
	\small$^{1}$Department of Physics, Kyoto University, Kyoto 606-8502, Japan.\and
	\small$^{2}$Max Planck Institute for Chemical Physics of Solids, D-01187 Dresden, Germany.\and
    \small$^{3}$Institute for Quantum Materials and Technology, Karlsruhe Institute of Technology, 76131 Karlsruhe, Germany.\and
	\small$^\ast$ogata.shiki.86c@st.kyoto-u.ac.jp
}

\begin{document} 

\maketitle

\begin{abstract} \bfseries \boldmath
In superconductors lacking local inversion symmetry, magnetic fields can drive a transition from even- to odd-parity superconducting states, enabled by staggered Rashba spin-orbit coupling. Despite their conceptual importance, experimental identification of such parity transitions has remained elusive. We determine the spin states across the field-induced phases of CeRh$_2$As$_2$, a model platform for locally noncentrosymmetric superconductivity. By extending the measurements to higher magnetic fields than in our previous studies, we access the full high-field superconducting regime and uncover features that were previously inaccessible. We identify a qualitative change in the spin susceptibility that distinguishes the low-field and high-field superconducting states, establishing their even- and odd-parity characters, respectively. The field-evolution of the spin susceptibility further reveals a region in which even- and odd-parity components coexist, likely associated with antiferromagnetic order that breaks inversion symmetry. These results provide definitive experimental evidence for a magnetic-field-driven superconducting parity transition in a locally noncentrosymmetric superconductor.
\end{abstract}

\noindent
%
Most unconventional superconductors are described using two fundamental degrees of freedom: spin and orbital. These degrees of freedom are coupled through the fermionic anti-commutation relation, resulting in even-parity spin-singlet and odd-parity spin-triplet superconducting (SC) states. In locally noncentrosymmetric systems, however, the presence of sublattice degrees of freedom allows for an odd-parity spin-singlet SC state, in which the order parameter of singlet pairing changes sign between sublattices \cite{T.Yoshida,D_Maruyama}. In such systems, a field-induced transition from a low-field even-parity spin-singlet SC state to a high-field odd-parity spin-singlet SC state has been theoretically predicted \cite{T.Yoshida,Sigrist_PDW_2014}. The SC multiphase reported in \CRA under the $c$-axis field is the only known examples of such a SC parity transition \cite{hakken,QDW_theta,CRA_Pressure_MPI,CRA_Pressure_US}, establishing it as a unique platform for investigating this phenomenon. However, definitive microscopic-experimental evidence for the SC order parameters is still lacking. Even-parity and odd-parity SC states can be distinguished through their spin susceptibility. Maruyama \textit{et al.} \cite{D_Maruyama} calculated that, for fields along the $c$ axis, the spin susceptibility decreases in the even-parity SC state but remains unchanged in the odd-parity SC state, with minimal dependence on the admixture of spin-singlet and spin-triplet components. Therefore, determining the spin susceptibility in each SC phase is essential for establishing the nature of the SC parity transition in CeRh$_2$As$_2$.\par
\CRA is a heavy-fermion superconductor with a SC transition temperature $T\subm{SC}\sim$ 0.35 K \cite{hakken}. Its crystal structure is a tetragonal CaBe$_2$Ge$_2$-type, locally noncentrosymmetric structure belonging to the space group $P4/nmm$ (No.~129, $D^{7}\subm{4h}$). There are two crystallographically inequivalent As and Rh sites: As(1) [Rh(1)] is tetrahedrally coordinated by Rh(2) [As(2)], as shown in Fig.~1A. \CRA exhibits two SC states under a $c$-axis field, with a SC-SC transition at $\mu_{0}H^{*}\sim$ 4 T, attributed to the low-field even-parity and high-field odd-parity SC states, respectively \cite{hakken}. Below $T_0 \sim$ 0.5 K, \CRA exhibits a non-trivial ordered state called phase I \cite{QDW,QDW_Los,QDW_new}. Previous studies have proposed that phase I is a non-magnetic quadrupolar-density-wave state arising from a quasi-quartet ground state of the crystal electric field \cite{QDW,Kondo_CEFhybridization_Xray}. However, muon-spin relaxation ($\mu$SR) and micro-Hall probe measurements revealed magnetic signals below $T_0$ \cite{muSR,microHall}, suggesting weak antiferromagnetic order \cite{Poland_AFM_1storder,T0phasediagram_theory}. Nuclear quadrupole resonance (NQR) and nuclear magnetic resonance (NMR) studies have shown that the signal intensity decreases below $T_0$, and that an internal field of antiferromagnetic (AFM) order develops nearly simultaneously with the onset of superconductivity \cite{Kibune,Ogata_c_old,Ogata_ab_old,Ogata_NQR_new}. These results suggest that slowly fluctuating AFM correlations emerge at $T_0$ and become static at $T\subm{N}$. The magnetic structure inferred from these NQR/NMR studies is a $\boldsymbol{Q}={0}$ A-type AFM with magnetic moments aligned along the $c$ axis (Fig.~1A), accompanied by an additional two-dimensional incommensurate in-plane modulation \cite{Ogata_NQR_new}. The former structure breaks global inversion symmetry \cite{Ogata_ab_old,cross-correlation_monopole}.\par
Here, we performed $^{75}$As-NMR measurements on a single-crystal sample of \CRA under a $c$-axis field to investigate the spin states of the SC pairing and the correlation between SC multiphases and magnetism. By extending the accessible field range to 10 T, exceeding the maximum field in our previous study of 5 T \cite{Ogata_c_old}, we revealed a SC phase that does not exhibit a reduction in the spin susceptibility at high magnetic fields. We also determined the critical field of the AFM order and established its connection to phase I through comparisons with early-stage samples.\par
%
We measured ac susceptibility to construct the $c$-axis magnetic field $H-T$ phase diagram of CeRh$_2$As$_2$. Figure 1B shows the temperature dependence of the ac susceptibility $\chi\subm{ac}$ at several magnetic fields up to 10 T. In addition to the pronounced diamagnetic signal at $T\subm{SC}$, a kink ascribed to the phase I at $T_0$ was clearly observed. Such signatures at $T_0$ had not been detected by previous susceptibility measurements outside the SC phase \cite{Kibune,Ogata_c_old,Ogata_ab_old,Ogata_NQR_new,QDW_Khanenko}. Their appearance here is attributed to the improved sample quality. We further detected $T_0$ inside the SC state through field-sweep measurement (see Fig.~3C). Figure 1C presents the $H-T$ phase diagram obtained from the ac susceptibility measurements. For reference, $T_0$ values reported in specific-heat measurements \cite{QDW_new} are also plotted, showing good agreement with our results. Compared with early-stage samples, phase I in the present crystal is markedly more robust against the $c$-axis field, persisting up to $\mu_{0}H_{0}\sim$ 7 T \cite{QDW,QDW_Los}. \par
\begin{figure}[htbp!]
   \begin{center}
   \includegraphics[width=0.8\linewidth]{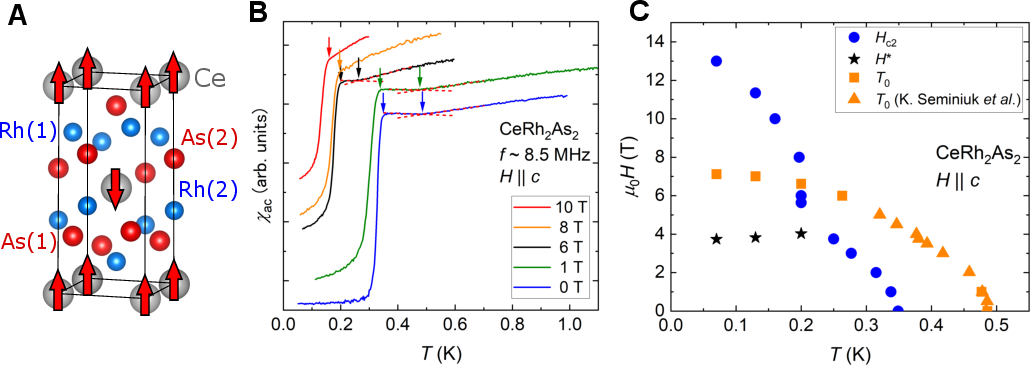}
   \end{center}
   \caption{\textbf{$\boldsymbol{H-T}$ phase diagram of CeRh$_{\boldsymbol {2}}$As$_{\boldsymbol{2}}$ for $\boldsymbol{H\parallel c}$.} (\textbf{A}) The magnetic structure of the AFM state in \CRA \cite{Ogata_ab_old,VESTA}. An additional two-dimensional incommensurate modulation is also proposed. (\textbf{B}) Temperature dependence of $\chi\subm{ac}$ at several magnetic fields for $H\parallel c$. Arrows mark $T_{SC}$ and $T_0$. The red dotted lines are linear fit below and above $T_0$. (\textbf{C}) $H-T$ phase diagram for $H\parallel c$ determined from the ac-susceptibility measurements. For reference, $T_0$ values reported in Ref.~\cite{QDW_new} are also shown.}
\end{figure}
\section*{Relation between Antiferromagnetic order and phase I}
We present the temperature evolution of the NMR spectrum at 1.2 T, 4.5 T, and 8.0 T for $H\parallel c$, as shown in Figs.~2A-C. The horizontal axis denotes the resonance frequency $f$ relative to $f_{0} = (\gamma\spsm{As}/2\pi) H$. At 1.2 T, the signal intensity decreases below $T_0\sim$ 0.5 K, and the signal at the As(2) site becomes barely observable at 0.4 K. The NMR spectrum of the As(1) site broadens below $T_0$, indicating the development of an internal field, although the broadening was observed only $T<T\subm{SC}$ at zero field. At the lowest temperature (0.06 K), weak peaks appear near -0.1 MHz and 0.3 MHz, corresponding to the NMR signals at the As(2) site split by the internal field of the AFM state. From the splitting, the internal field at the As(2) site is estimated to be $\sim$ 25 mT and oriented along the $c$-axis, consistent with our NQR results \cite{Ogata_NQR_new}. As shown in Fig.~2B, a clear broadening of the linewidth was also observed at 4.5 T at low temperatures, demonstrating that the AFM order persists at this field. This behavior contrasts with that of the early-stage sample, in which the AFM signature disappeared above 4.0 T \cite{Ogata_c_old}. In contrast, at 8.0 T (Fig.2C), no significant increase in linewidth was observed down to the lowest temperature (0.05 K), indicating the absence of the AFM order. Given that the critical field of phase I is $\mu_{0}H_0 \sim$ 7 T, these results imply that phase I is essential for the emergence of the static AFM state.\par
\begin{figure}[htbp!]
   \begin{center}
   \includegraphics[width=0.75\linewidth]{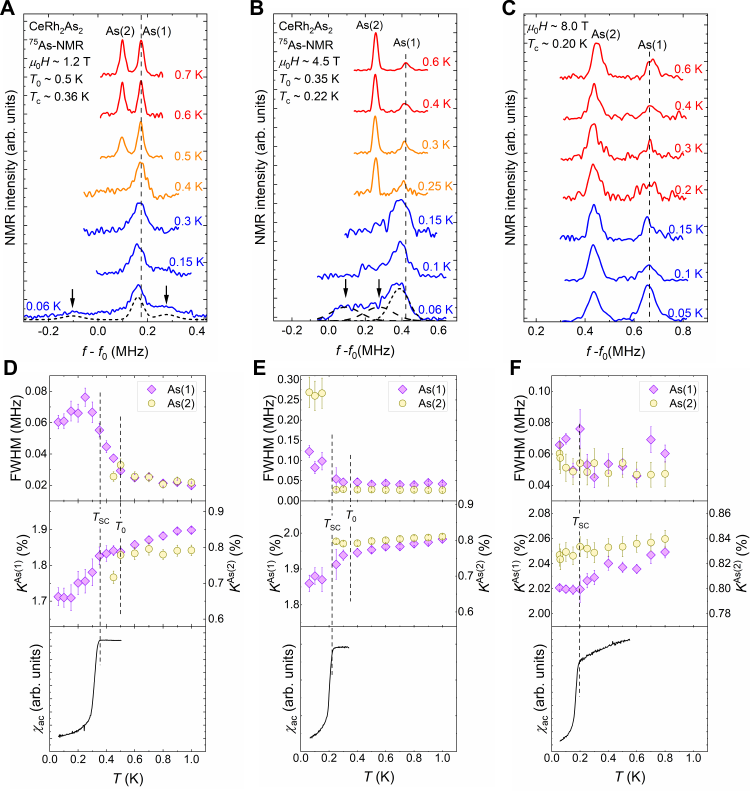}
   \end{center}
   \caption{\textbf{Temperature evolution of the NMR spectrum.} (\textbf{A-C}) $^{75}$As-NMR spectra at 1.2 T, 4.5 T, and 8.0 T for $H\parallel c$, measured at various temperatures. $f_0=(\gamma\spsm{As}/2\pi) H$ corresponds to the NMR frequency when $K=0$ and $\theta = 0$. The dotted curves represent the Gaussian fits to the spectra at the lowest temperature. The arrows indicate the peak positions of the split As(2) spectrum. (\textbf{D-F}) Temperature dependence of (Top) FWHM, (Middle) the Knight shift at each As site and (Bottom) the ac magnetic susceptibility. The purple diamonds and yellow circles represent the results of the As(1) and As(2) site, respectively. $T\subm{SC}$ and $T_0$ are indicated by the dashed lines.}
\end{figure}
%
To determine the critical field of the AFM order, we measured the field dependence of the internal field at the As(2) site. The internal field was extracted from the splitting of the NMR spectrum at the lowest temperature. As shown in Fig.~3A, the internal field decreases steadily with increasing field, vanishing around 8 T. This behavior indicates that the AFM order disappears at $\mu_{0}H_0 \sim $ 7 T. In the early-stage samples, by contrast, the internal field collapsed at near $\mu_{0}H^{*}\sim$ 4 T, where $T_0$ is hardly detected above 4 T. This behavior is accounted for by the higher robustness of phase I in the present sample ($H_0 \sim$ 7 T) compared with early-stage samples \cite{QDW_new}, resulting from the improved sample homogeneity. Such a sample dependence further strengthens the link between the AFM order and the phase I. \par
\begin{figure}[htbp!]
   \begin{center}
   \includegraphics[width=0.4\linewidth]{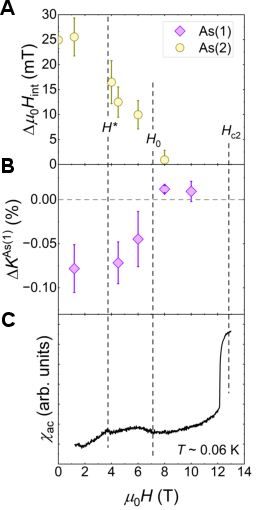}
   \end{center}
   \caption{\textbf{Field evolution of the internal field and the Knight shift.} (\textbf{A-C}) $c$-axis field dependence of (\textbf{A}) the internal field $H\subm{int}$ at the As(2) site, (\textbf{B}) the reduction in the Knight shift $\Delta K$ at the As(1) site, and (\textbf{C}) the ac susceptibility $\chi\subm{ac}$. The purple diamonds and yellow circles represent the results of the As(1) and As(2) site, respectively. $H\subm{int}$ is estimated from the splitting $\Delta f$ of the NMR spectrum at the As(2) site using $\Delta\mu_{0}H\subm{int} = \frac{\Delta f}{2}/(\frac{\gamma\spsm{As}}{2\pi})$. In estimating $\Delta K$, the normal-state temperature dependence of the Knight shift has been subtracted. $H^{*}$, $H_0$ and $H\subm{c2}$ are indicated by the dashed lines.}
\end{figure}
%
Next, we probe magnetic fluctuations using the nuclear spin-spin relaxation rate $1/T_2$ under various magnetic fields. Figure 4 summarizes the temperature dependence of $1/T_2$ over range of magnetic field. At 1.2 T, $1/T_2$ begins to increase near $T_0$ and shows a plateau (or slight decrease) below $T\subm{SC}$. This temperature dependence closely resembles the evolution of the full width at half maximum (FWHM) of the As(1) site spectrum and the internal field detected by a $\mu$SR measurements \cite{muSR}, suggesting that $1/T_2$ captures fluctuations associated with the order parameter in the phase I. In our NQR measurements, no internal field is detected between $T_0$ and $T\subm{SC}$. These findings imply that the magnetic fluctuations at zero field occur on a time scale that is undetectable by NQR but detectable by the $\mu$SR measurement \cite{muSR,Ogata_NQR_new}, and that they slow down under a $c$-axis field, making them observable in the NMR spectrum and in $1/T_2$ measurement. At 4.5 T and 8.0 T, $1/T_2$ exhibits a Curie-Weiss-like divergence already from $T>T_0$, followed by critical slowing down below $T\subm{SC}$. This indicates the emergence of additional magnetic fluctuations at high fields. The divergence of $1/T_2$ is strongest at 4.5 T, suggesting the proximity of a quantum critical point or the critical end point near this field \cite{NFL_Khanenko}. Although the values of the Knight shift and the normal-state $1/T_2$ are smaller at the As(2) site than those at the As(1) site for all measured fields, the divergence toward $T\subm{SC}$ is more pronounced, suggesting the involvement of AFM fluctuations. \par
\begin{figure}[htbp!]
   \begin{center}
   \includegraphics[width=0.9\linewidth]{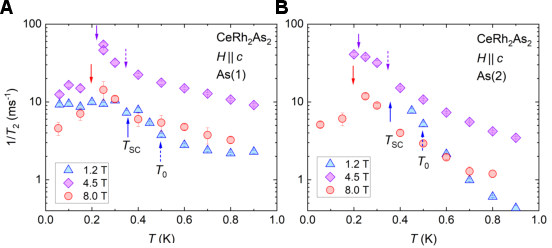}
   \end{center}
   \caption{\textbf{Critical behavior of magnetic fluctuations.} (\textbf{A,B}) Temperature dependence of nuclear spin-spin relaxation rate $1/T_2$ at (\textbf{A}) the As(1) site and (\textbf{B}) the As(2) site. The blue triangles, purple diamonds, and red circles represent the results for 1.2 T, 4.5 T, 8.0 T, respectively. $T\subm{SC}$ and $T_0$ are indicated by the solid and dotted arrows, respectively.}
\end{figure}
\subsection*{Spin state between two superconducting phases}
To evaluate the spin susceptibility, the NMR spectra were fitted using a two-peak Gaussian model, and the Knight shift was extracted using peak frequency together with the NQR frequency $\nu\subm{Q}$ and the misalignment angle $\theta$ relative to the $c$ axis. The misalignment $\theta$ was estimated from the normal-state NMR peak positions, yielding $\theta \sim 1.6\tcdegree$ for measurements below 7 T and $\theta\sim 7.3\tcdegree$ for those above 7 T. The slight field-dependence of the normal-state Knight shift is due to a slight deviation in the estimation of $\theta$. As shown in Figs.~2D-F, all fields display a weak decrease in the Knight shift upon cooling in the normal state, consistent with the low-temperature trend in the bulk susceptibility \cite{Kibune_normal}. Below $T\subm{SC}$, however, the Knight shift shows an additional reduction beyond the normal-state temperature dependence at 1.2 T and 4.5 T. In sharp contrast, no reduction was observed below $T\subm{SC}$ at 8.0 T. The absence of a Knight-shift decrease at a field far below the upper critical field $\mu_{0}H\subm{c2}\sim$ 13 T is consistent with the behavior expected for an odd-parity SC state \cite{D_Maruyama}. These results provide compelling experimental evidence for a field-induced transition to an odd-parity SC state.\par
To elucidate how the spin state evolves across the field-induced SC multiphases, we examined the field dependence of the Knight-shift reduction $\Delta K$ at the As(1) site. $\Delta K$ was quantified as 
\begin{flalign}
    \Delta K = K(0.06K) - K(0.6 K) + \frac{\partial K\subm{normal}}{\partial T} \times (0.6  - 0.06 ),
\end{flalign}
where the last term accounts for the temperature dependence of the normal-state Knight shift. The contribution of SC diamagnetism $K\subm{dia}$ \cite{Kdia} is negligibly small in this field range because $H\subm{c1}/H$ is extremely small. Even at the lowest field (1.2 T), where the effect is largest in this study, $K\subm{dia}$ amounts to only $\sim$ 0.003 \% \cite{Ogata_c_old,supplementary}. Because the As(2) site is strongly influenced by the internal field of the AFM state and has a smaller hyperfine coupling constant $A\subm{hf}$ than As(1) ($A\spsm{As(1)}\subm{hf} = 1.55$ T/$\mu\subm{B}$ and $A\spsm{As(2)}\subm{hf} = 0.27$ T/$\mu\subm{B}$) \cite{Kibune_normal}, we use the Knight shift at the As(1) site to discuss the spin susceptibility. The field dependence of $\Delta K$ shows no discernible anomaly across $\mu_{0}H^*\sim$ 4 T, consistent with our results on the early-state sample \cite{Ogata_c_old}. Above $H^*$, however, $|\Delta K|$ is progressively suppressed with increasing field, and no Knight-shift reduction is observed at 8.0 T and 10.0 T, both well below $H\subm{c2}$. This behavior differs fundamentally from the field-induced quasiparticle density-of-states enhancement (Volovik effect) expected for a spin-singlet superconductor, where $|\Delta K|$ decreases continuously to zero at $H\subm{c2}$ \cite{Matsubayashi_Volovik,Fese_Volovik}. 
\par
To assess the spin state of the SC phases, we estimate the Pauli-limiting field $H\subm{P}$ from the Knight-shift reduction $\Delta K$ as in our previous study \cite{Ogata_c_old}. In a spin-singlet superconductor, the decrease in spin susceptibility $\delta\chi$ below $T\subm{SC}$ constrains $H\subm{P}$ through the relation $\mu_{0}H\subm{P}(0) = \mu_{0}H\subm{c}/\sqrt{|\delta\chi|}$, where $\delta \chi$ is obtained from $\Delta K$ via $\delta\chi = (\mu\subm{B}N\subm{A}/A\subm{hf})\Delta K$. At 1.2 T in the low-field SC (SC1) phase, $\Delta K\sim$ -0.08\% at the As(1) site yields $\mu_{0}H\subm{P}(0)\sim$ 3.9 T, in agreement with $\mu_{0}H^{*}\sim$ 4 T. This consistency indicates that the SC1 state behaves as an even-parity, spin-singlet-like state which is limited by Pauli-limiting effect. At 4.5 T in the high-field SC (SC2) phase, the Knight shift still decreases ($\Delta K\sim$ -0.07\%) and the corresponding Pauli-limiting field $\mu_{0}H\subm{P}(0)\sim$ 4.0 T remains far below $\mu_{0}H\subm{c2}\sim$ 13 T. This discrepancy indicates that the SC2 state cannot be described as a conventional spin-singlet state, even though a bit smaller $|\Delta K|$ than that in the SC1 state. These trends are consistent with our previous results \cite{Ogata_c_old}. At 8.0 T, the Knight shift shows no reduction, corresponding to $H\subm{P} = \infty$, as expected for an odd-parity SC state. The Knight-shift decrease observed at 4.5 T thus represents a nontrivial feature not anticipated by existing theory \cite{D_Maruyama}.
\par
%
We now discuss the origin of the Knight-shift reduction observed between 4 T to 7 T. Although this field range coincides with the region where the AFM order persists, the reduction cannot be attributed to an underestimation of the Knight shift caused by the internal field in the AFM state. Our previous NQR study \cite{Ogata_NQR_new} proposed an $\boldsymbol{Q}={0}$ A-type AFM structure with a $c$-axis moments, accompanied by a two-dimensional incommensurate in-plane modulation. In the former structure, the internal field cancels at the As(1) site, and in the latter, the internal field lies primarily within the $ab$ plane \cite{Ogata_NQR_new}. In the NMR measurements performed under a field applied along the $c$ axis that is much larger than the internal field ($H\subm{int}\sim$ 13 mT), the influence of the in-plane internal fields is negligible on the peak position of the NMR spectrum. Any field-induced ferromagnetic component would shift the spectrum to higher frequencies and therefore cannot cause a reduction in the Knight shift. Moreover, at 1.2 T the Knight shift begins to decrease at $T\subm{SC}$, whereas the linewidth broadening associated with magnetism onsets at $T_0$. This clear separation of onsets further excludes the internal field of the AFM state as the origin of the Knight-shift reduction. \par
Next, we consider the possibility of pseudo-$d$-vector rotation in an odd-parity SC state. In spin-triplet superconductors with strong spin-orbit coupling, the Knight shift decreases when the $d$-vector has a component parallel to the applied field. With increasing field, this reduction is gradually suppressed, and $\Delta K$ becomes zero well below $H\subm{c2}$, a behavior commonly interpreted as a field-induced rotation of the $d$-vector \cite{UTe2_d-vector_rotation,d-vector_rotation_machida}. The field evolution of $\Delta K$ in the SC2 phase resembles this phenomenon, suggesting an analogy to pseudo-$d$-vector rotation. However, a decrease in the Knight shift for $H\parallel c$ would require the pseudo-$d$-vector to be aligned along the $c$ axis. Theoretical studies, by contrast, show that odd-parity SC state relevant to \CRA possesses an in-plane pseudo-$d$-vector \cite{D_Maruyama, Cavanagh_theory,Nogaki_quantum_geometry}, implying that $\Delta K$ should be zero above $H^{*}$. Interpreting the observed reduction in the Knight shift as pseudo-$d$-vector rotation would therefore require invoking an unconventional configuration of the spin texture within the odd-parity SC state.\par
As a third scenario, we consider the coexistence of the even- and odd-parity superconductivity. In this picture, the reduction in the Knight shift above $H^{*}$ originates from a coexisting even-parity component in the SC2 phase. At higher fields than 8.0 T, the even-parity component is no longer present, which explains the absence of any Knight-shift reduction. Theoretically, such coexistence has been proposed at the vicinity of $H^*$ \cite{Minamide_meron} and within the region where superconductivity overlaps with phase I \cite{magne-induced_evenodd}. The coexistence of even- and odd-parity components becomes possible when the global inversion symmetry is broken. Notably, the magnetic structure we proposed includes a $\boldsymbol{Q}={0}$ A-type AFM structure, which itself breaks global inversion symmetry. Therefore, it is reasonable to understand that the Knight-shift reduction appears in the field range where superconductivity coexists with the AFM state.\par
%
In conclusion, using a higher-quality sample we performed $^{75}$As-NMR measurements to investigate the magnetic and SC properties of CeRh$_2$As$_2$. Unlike early-stage samples, the AFM state persists in the SC2 phase and vanishes only when phase I is suppressed at $H_0$, demonstrating that the AFM order originates from phase I. The spin susceptibility decreases in the SC1 phase but remains unchanged above 8.0 T in the SC2 phase, providing direct microscopic evidence for an even- to odd-parity SC transition. In the intermediate field range between $H^{*}$ and $H_0$, the Knight-shift reduction indicates the coexistence of even- and odd-parity SC components. These findings not only establish a clear experimental foundation for field–induced parity-switching superconductivity, but also open new avenues for exploring mixed-parity superconductivity and its coupling to magnetic order in locally noncentrosymmetric systems.



\clearpage 

%
\bibliography{thesis_newNMR_c} 
\bibliographystyle{sciencemag}

%
%
%
%
%
%


\subsection*{Acknowledgments}
\paragraph*{Funding:}
This work was partially supported by the Kyoto University LTM Center and Grants-in-Aid for Scientific Research (KAKENHI) (Grants No. JP20KK0061, No. JP20H00130, No. JP21K18600, No. JP22H04933, No. JP22H01168, No. JP23K22439, No. JP23H01124, No. JP23K25821, No. JP24KJ1360, and No. JP25H00609). This work was also supported by JST SPRING (grant number JPMJSP2110) and research support funding from the Kyoto University Foundation, and ISHIZUE 2024 of Kyoto University Research Department Program, and Murata Science and Education Foundation. C. G. and E. H. acknowledge support from the DFG program Fermi-NESt through Grant No. GE 602/4-1. Additionally, E. H. acknowledges funding by the DFG through CRC1143 (Project No. 247310070) and the Würzburg-Dresden Cluster of Excellence on Complexity and Topology in Quantum Matter—ct.qmat (EXC 2147, Project ID 390858490) and by the ERC Consolidator Grant Ixtreme (GA 101125759). Seunghyun Khim acknowledges support from the DFG through KH 387/1-1.
\paragraph*{Author contributions:}
K. I. and Shunsaku Kitagawa implemented this project. M. B., E. H., C. G., and Seunghyun Khim synthesized and characterized the samples. S. O., T. Y., Shunsaku Kitagawa, and K. I. performed the NMR measurements and analysis. S. O., Shunsaku Kitagawa, and K. I. drafted the manuscript. All authors contributed to interpret the experimental results and to finalize the manuscript.
\paragraph*{Competing interests:}
The authors declare that they have no competing interests.
\paragraph*{Data and materials availability:}
The data supporting the findings of this study will be made publicly available through the Kyoto University Repository for Navigating Academic Information (KURENAI) upon publication of the article.


\subsection*{Supplementary materials}
Materials and Methods\\
Supplementary Text\\
Figs. S1 to S4\\
References \textit{(35-\arabic{enumiv})}\\ 


\newpage


\renewcommand{\thefigure}{S\arabic{figure}}
\renewcommand{\thetable}{S\arabic{table}}
\renewcommand{\theequation}{S\arabic{equation}}
\renewcommand{\thepage}{S\arabic{page}}
\setcounter{figure}{0}
\setcounter{table}{0}
\setcounter{equation}{0}
\setcounter{page}{1} 


\begin{center}
\section*{Supplementary Materials for\\ \scititle}

    Shiki~Ogata$^{1\ast}$,
    Takuto~Yamada$^{1}$,
    Shunsaku~Kitagawa$^{1}$,
    Kenji~Ishida$^{1}$,\\
	Manuel~Brando$^{2}$,
    Elena~Hassinger$^{3,2}$,
    Christoph~Geibel$^{2}$,
    Seunghyun~Khim$^{2}$\\
\small$^\ast$Corresponding author. Email: ogata.shiki.86c@st.kyoto-u.ac.jp\\
\end{center}

\subsubsection*{This PDF file includes:}
Materials and Methods\\
Supplementary Text\\
Figures S1 to S4\\

\newpage


\subsection*{Materials and Methods}
\subsubsection*{Sample preparation}
We have partially modified the synthesis condition described in the previous study \cite{hakken}, as in  Ref.~\cite{QDW_new}. Elemental metals Ce, Rh, As, and Bi were placed in an alumina crucible with the ratio of Ce:Rh:As:Bi = 1:2:2:30. The crucible was sealed in a Ta tube filled with 1 bar Ar. After being Welded in an arc melter, the Ta tube wrapped with Zr foil was located in an Ar-filled vertical tube furnace. The furnace was heated to 1280 ${}^\circ$C for three days and slowly cooled down to 750 ${}^\circ$C at a rate of 2 ${}^\circ$C/h. Single crystals were obtained by removing the Bi flux using diluted nitric acid. The typical crystal dimensions were 1.5 $\times$ 1.0 $\times$ 0.5 mm$^3$.
\subsubsection*{ac susceptibility measurements}
The magnetic field dependence of $T\subm{SC}$ and $T_0$ was confirmed by high-frequency ac susceptibility $\chi\subm{ac}$ measurements using the NMR tank circuit. Changes in the susceptibility associated with the SC state and phase I modify the impedance of the tank circuit, which in turn shift its resonance frequency at $T\subm{SC}$ and $T_0$. The typical frequency for the ac susceptibility measurements was $f\sim$ 8.5 MHz.

\subsubsection*{NMR measurements}
An NMR spectrometer with a 100-W power amplifier (0 dB input; Thamway Product N146-5049A) was used for all measurements. A conventional spin-echo method were used for NMR measurements. All measurements were performed using a $^3$He-$^4$He dilution refrigerator, with the sample immersed in the $^3$He-$^4$He mixture to minimize radio-frequency (RF) heating during measurements. The magnetic field was calibrated using $^{63}$Cu- and $^{65}$Cu-NMR signals from the NMR coil (nuclear gyromagnetic ratios $^{63}\gamma /2\pi = 11.289$ MHz/T and $^{65}\gamma /2\pi = 12.093$ MHz/T, respectively). Reflecting two crystallographically inequivalent As sites, two NMR peaks were observed under all measurement conditions. The site assignments of these two peaks follow Ref.~\cite{Kibune}. In principle, the anisotropy of magnetic fluctuations can be examined by comparing the nuclear spin-lattice relaxation rate $1/T_1$ and the nuclear spin-spin relaxation rate $1/T_2$. In CeRh$_2$As$_2$, however, substantial RF-pulse-induced heating precludes reliable $1/T_1$ measurements. Consequently, we focused on $1/T_2$ measurements, which can be performed using weaker RF pulses. The relaxation curves obtained in the $1/T_2$ measurements were well described by a single-exponential function, $A\exp(-t/T_2) + C$, from which $T_2$ was extracted.
\subsubsection*{Field alignment}
For NMR measurements below (above) 7 T, we used a SC magnet generating a horizontal (vertical) field and combined it with a single-axis rotator to align the field parallel to the $c$ axis. With these setups, the magnetic field direction could be rotated within the $ac$ plane of the sample. In the former setup (setup 1), the field direction was verified by measuring the diamagnetic shielding signals using NMR coil. Figure S1A shows the angular ($\theta$) dependence of the diamagnetic shielding signal, where $\theta$ denotes the angle of the magnetic field from the $c$ axis toward the $ab$ plane. The ac excitation field is parallel to the $ab$ plane and perpendicular to the static field, with a typical frequency of $f\sim$ 9 MHz. As $\theta$ increases, the upper critical field $H\subm{c2}$ is suppressed, consistent with previous reports \cite{QDW_theta}. In the latter setup (setup 2), the field direction was confirmed from the angular dependence of the NMR peak frequency at the As(1) site in the normal state. Figure S1B displays the $\theta$ dependence of the NMR peak frequency at the As(1) site, which exhibits a clear minimum at $\theta \sim$ 0$\tcdegree$, confirming alignment close to the $c$ axis. To quantify residual misalignment that cannot be corrected by single-axis rotation, we further estimated the misalignment angle from the field dependence of the NMR peak frequency in the normal state. In the absence of misalignment, the resonance frequency of the NMR central transition is given by $f = \gamma H (1+K)$. When misalignment present, deviations from this relation occur. Such deviations are particularly pronounced at magnetic fields where the Zeeman splitting $\gamma H (1+K)$ becomes comparable to the NQR frequency $\nu\subm{Q}$ [As(1):$\sim$ 4.3 T, As(1): $\sim$ 1.5 T]. As shown in Fig.~S2, experimental data are best reproduced with misalignment angles of $\theta \sim$ 1.6$\tcdegree$ for setup 1 and $\theta \sim$ 7.3$\tcdegree$ for setup 2.


\subsection*{Supplementary Text}
\subsubsection*{Heat-up test using phase-detection method}
We evaluated the RF-pulse-induced heating effects in the NMR measurements and verified the persistence of superconductivity during the measurements. When an RF pulse is applied, the surface region of the sample penetrated by the RF pulse is instantaneously heated, after which the heat immediately diffuses throughout the entire sample and into $^3$He-$^4$He mixture. As a result, the transient heating that occurs at the moment the NMR signal is detected cannot be directly monitored by a thermometer \cite{Heat-up_SRO}. To estimate the actual temperature of the electron system, we used a phase-detection method using an RF detection pulse \cite{Heat-up_SRO,UTe2_Knight_shift}. In this method, a sufficiently weak RF pulse (detection pulse) is applied to the NMR tank circuit with the sample, and the returned detection pulse is monitored with the NMR receiver. Changes in the intensity or phase of the returned pulse related to variations in the SC diamagnetic response, enabling us to probe the electronic temperature immediately after the NMR RF pulse. Figure S3 summarizes the results of the phase-detection measurements. As shown in Fig.~S3(A, C, and E), without NMR pulses, the intensity of the returned detection pulse changes below $T\subm{SC}$. When NMR pulses are applied, the intensity varies with pulse power at 4.5 T and 8.0 T, indicating RF-pulse-induced heating that suppresses superconductivity. In contrast, at 1.2 T, no appreciable change in the intensity was observed, demonstrating that heating effect is negligible under these conditions. This difference in heating behavior possibly attributes to variations in the NMR frequency. All NMR measurements in this study were performed at the RF power indicated by the arrows in Fig.~S3, which ensures that superconductivity is preserved even after the application of the NMR pulse.

\subsubsection*{Magnetic field evolution of the NMR spectrum}
Figure S4 shows the field evolution of the NMR spectrum in the normal state (0.6 K) and in the SC state (0.06 K or 0.05 K). The horizontal axis represents $f-f_0 = f - (\gamma/2\pi) H $. The field dependence of the NMR spectra is influenced by a misalignment of the applied field. Based on these spectra, we extracted the field dependence of FWHM at the lowest temperature and $\Delta K$, which are presented in Fig.~3.

\subsubsection*{Diamagnetic contribution to the Knight shift}
The SC diamagnetic shielding leads to a reduction in the Knight shift. The diamagnetic contribution to the Knight shift $K\subm{dia}$ at 0 K can be approximately expressed as \cite{Kdia}
\begin{flalign}
K\subm{dia} = - \frac{H_{c1}}{H}\frac{\ln{\left(\frac{\beta\lambda_d}{\sqrt{e}\xi}\right)}}{\ln{\kappa}}.
\end{flalign}
Here, $H_{c1}$ is the lower critical field, $\beta$ is a factor determined by the vortex lattice structure and is 0.38 for the triangular vortex lattice, and $\lambda_d$ is the distance between the vorteces, given by the relation $\phi_{0} = \left(\sqrt{3}/2\right)\lambda^{2}_{d}(\mu_{0}H\subm{ext})$. $e$ is Euler's number, $\kappa$ is the Ginzburg-Landau (GL) parameter, and $\xi$ is the GL coherence length. Using the upper critical field $\mu_{0}H_{c2}=$ 14 T and thermodynamic critical field $\mu_{0}H_{c} =$ 31 mT \cite{hakken}, we obtain $\mu_{0}H_{c1} =$ 0.40 mT, $\xi=$ 4.85 nm, and $\kappa =$ 319 \cite{Ogata_c_old}. 

\subsubsection*{Estimation of Pauli-limiting field}
In spin-singlet superconductors, the Pauli limiting field $H\subm{P}$ is related to the reduction in spin susceptibility $\delta \chi$ through the relation
\begin{flalign}
    \frac{1}{2}\delta\chi\mu_{0}H\subm{P}(0)^2 = \frac{1}{2}\mu_{0}H^{2}\subm{c}.
\end{flalign}
This relation yields $\mu_{0}H\subm{P}(0) = \mu_{0}H\subm{c}/\sqrt{|\delta\chi|}$, where $\delta\chi$ can be evaluated from $\Delta K$ as $\delta\chi = (\mu\subm{B}N\subm{A}/A\subm{hf})\Delta K$. In the SC1 state (1.2 T), $\Delta K$ at the As(1) site is approximately -0.08 \%; resulting in an estimated $\mu_{0}H\subm{P}(0)\sim$ 3.9 T, using $\mu_{0}H\subm{c} = 31$ mT and the hyperfine coupling constant $A\spsm{As(1)}\subm{hf} = 1.55$ T/$\mu\subm{B}$ \cite{Kibune_normal}. At 4.5 T in the SC2 state, $\Delta K$ at the As(1) site is approximately -0.07 \% , yielding $\mu_{0}H\subm{P}(0)\sim$ 4.0 T.



\begin{figure} 
	\centering
	\includegraphics[width=0.9\textwidth]{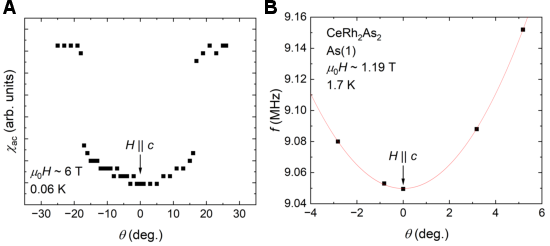} 
	\caption{\textbf{Field alignment to the $c$ axis.}
		(\textbf{A}) Field-angle dependence of the diamagnetic shielding signal measured in setup 1 at $\mu_{0}H \sim $ 6 T and $T\sim$ 0.06 K. The angle $\theta$ is defined as the deviation of the magnetic field from the $c$ axis toward the $ab$ plane. The symmetric peak around $\theta =$ 0$\tcdegree$ reflects the diamagnetic signal of the high-field SC state. (\textbf{B}) Field-angle dependence of the NMR peak frequency at the As(1) site in the normal state. The red solid curve represents a fit to the experimental data.}
\end{figure}

\begin{figure} 
	\centering
	\includegraphics[width=0.7\textwidth]{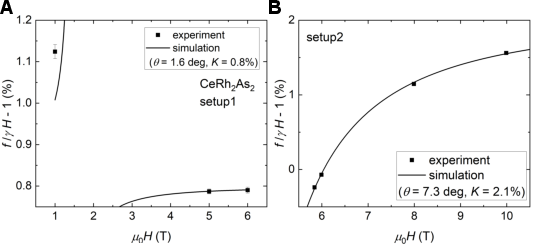} 
	\caption{\textbf{Estimation of the misalignment angle from the NMR peak frequency.}
		(\textbf{A,B}) Magnetic-field dependence of the NMR peak frequencies for (\textbf{A}) setup 1 and (\textbf{B}) setup 2. Solid curves represent fits to the experimental data obtained from NMR simulations.
        }
\end{figure}

\begin{figure} 
	\centering
	\includegraphics[width=0.7\textwidth]{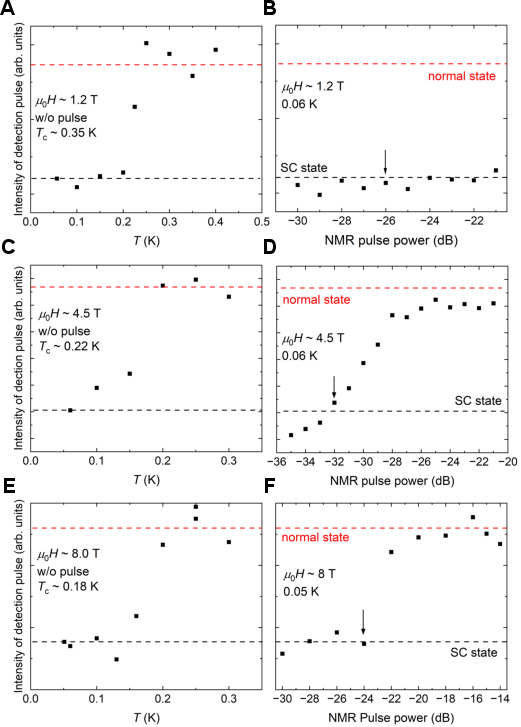}
	\caption{\textbf{Evaluation of RF-pulse induced heating at different magnetic fields.}
		(\textbf{A,C,E}) Temperature dependence of the intensity of the returned detection pulse at (\textbf{A}) 1.2 T, (\textbf{C}) 4.5 T, and (\textbf{E}) 8.0 T. (\textbf{B,D,F}) NMR pulse power dependence of the intensity of the returned detection pulse. The red and black dotted lines indicate the results without NMR pulse in the normal state and the SC state, respectively. The arrows indicate the pulse power we used in the NMR measurements.
        }
\end{figure}

\begin{figure} 
	\centering
	\includegraphics[width=0.5\textwidth]{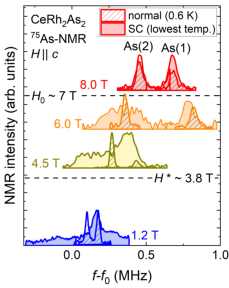} 

	\caption{\textbf{Magnetic field evolution of the NMR spectra.}
		The mesh-shaded spectra correspond to the normal state (0.6 K), while the colored spectra represent the SC state (0.06 K or 0.05 K).
        }
\end{figure}



\end{document}